\documentclass[11pt,leqno]{article}

\usepackage[T1]{fontenc}
\usepackage[utf8]{inputenc}
\usepackage{mathpazo}
\usepackage{microtype}
\usepackage[margin=0.93in]{geometry}
\usepackage{amsmath,amssymb,amsthm}
\usepackage{upgreek}

\allowdisplaybreaks[3]

\usepackage{graphicx}
\usepackage{booktabs}
\usepackage{array}
\usepackage{tabularx}
\usepackage{multirow}
\usepackage{float}

\usepackage{xcolor}
\usepackage{colortbl}
\usepackage{tikz}

\usepackage{enumitem}

\usepackage[authoryear,round]{natbib}

\usepackage{hyperref}
\usepackage[nameinlink,noabbrev]{cleveref}

\crefname{Theorem}{Theorem}{Theorems}
\Crefname{Theorem}{Theorem}{Theorems}

\crefname{Lemma}{Lemma}{Lemmas}
\Crefname{Lemma}{Lemma}{Lemmas}

\crefname{Corollary}{Corollary}{Corollaries}
\Crefname{Corollary}{Corollary}{Corollaries}

\crefname{Proposition}{Proposition}{Propositions}
\Crefname{Proposition}{Proposition}{Propositions}

\crefname{Example}{Example}{Examples}
\Crefname{Example}{Example}{Examples}

\crefname{equation}{Equation}{Equations}
\Crefname{equation}{Equation}{Equations}

\crefname{section}{Section}{Sections}
\Crefname{section}{Section}{Sections}

\usepackage{xurl}
\newtheorem{Theorem}{Theorem}
\newtheorem{Lemma}{Lemma}
\newtheorem{Proposition}{Proposition}

\theoremstyle{definition}

\newtheorem{Example}{Example}

\newcommand{\orcidlink}[1]{%
  \href{https://orcid.org/#1}{%
    \raisebox{-0.15em}{%
      \includegraphics[height=1em]{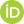}%
    }%
  }%
}

\hypersetup{
    colorlinks=true,
    linkcolor=blue,
    citecolor=blue,
    urlcolor=blue,
    pdftitle={Firm Entry, Timing, and Market Choice in Cournot and Stackelberg Duopoly},
    pdfauthor={Agim Kukeli, Benjamin Widner, Xiaoran Fan, John Pike}
}

\title{
Firm Entry, Timing, and Market Choice in Cournot and Stackelberg Duopoly
}

\author{
Agim Kukeli$^{1}$\orcidlink{0000-0002-7613-5556}
\and
Benjamin Widner$^{2}$\orcidlink{0000-0002-3202-2218}
\and
Xiaoran Fan$^{3}$\orcidlink{0009-0006-4616-0319}
\and
John Pike$^{3}$\orcidlink{0000-0002-2028-2960}
}

\date{}

\begin{document}

\maketitle

\vspace{-1.5em}

\begin{center}
\small
$^{1}$ Department of Economics, Lamar University\\
$^{2}$ Department of Economics, New Mexico State University\\
$^{3}$ Department of Mathematics, Bridgewater State University

\vspace{6pt}

\end{center}


\begin{abstract}

This paper develops a dynamic model of firms' entry timing and
market choice under demand shocks and strategic interaction.
Competing firms decide whether to enter early or delay, and
whether to produce domestically or abroad, before making
output decisions. We derive closed-form quantity games for
Cournot equilibrium output and the Stackelberg hierarchy.
With minimal assumptions, the study establishes conditions
for symmetric and asymmetric entry and location choices, as
well as fully mixed symmetric equilibria. We identify the
cost-demand shock (premium) threshold that determines firms'
entry timing and location. The model also shows how firms may
randomize over both entry timing and location when strategic
incentives interact with demand shocks. Numerical examples
are provided. Timing, location, and mixed-strategy choices
determine market structure and firms' competitive position.
By modeling firms' joint decisions about when and where to
enter, the study offers a framework for understanding
their behavior.

\end{abstract}




\section{Introduction}
\label{sec:intro}

This study examines how firms in a duopoly compete simultaneously over a common quantity of an identical good in domestic and 
foreign markets when period-one demand is subject to adverse demand shocks or a demand premium. The analysis allows firms to 
choose between pure and mixed strategies. This research extends \citet{HamiltonSlutsky1990} on the timing of Cournot and Stackelberg 
quantity games and \citet{HorstmannMarkusen1992} on location choices. Uncertainty is introduced by allowing demand disturbances 
(either an adverse demand shock or a demand premium) and strategic uncertainty, whereby firms choose entry period and location with 
assigned probabilities.

COVID-19 has fundamentally reshaped the world, and business is no exception. Firm-level uncertainty increased after COVID-19 
\citep{GrahamEtAl2024}, and both business entry and exit surged \citep{DeckerHaltiwanger2022,DeckerHaltiwanger2023}. 
Trade costs rose, and international trade collapsed sharply during COVID-19 \citep{Benguria2021,BerthouStumpner2024}, raising concerns 
about global value chains \citep{KanoOh2020,BacchettaEtAl2024}. Rising uncertainty in the global market has been further amplified by 
recent events, including the US–China trade conflict and the Russia–Ukraine war, and the debate over globalization versus deglobalization 
has regained attention \citep{Antras2020,Contractor2022,GopinathEtAl2025}. These changes highlight the importance of understanding 
how firms make entry decisions on timing and market choice (domestic or foreign) in an uncertain environment. 

Uncertainty plays a central role in entrepreneurial decision-making \citep{Knight1921}, shaping firms’ entry and exit decisions 
\citep{Dixit1989}, the timing of investment \citep{Pindyck1991,DixitPindyck1994}, and investment levels or intensity 
\citep{Kellogg2014,GulenIon2016,KimKung2017}. \citet{Dixit1989} shows that when costs are sunk, uncertainty creates distinct entry and 
exit thresholds for market prices, thereby delaying firms’ decisions to enter or exit. As \citet{Pindyck1991} reviews, firms face irreversible 
investment decisions, such as building a factory, that create economic value in waiting. \citet{DixitPindyck1994} and \citet{Kukeli2022} also 
show that as uncertainty rises, firms tend to delay commitment and wait for better information before making costly decisions. Regarding 
investment levels, empirical research consistently finds a negative relationship between uncertainty and firm investment. \citet{Kellogg2014} 
finds that oil drilling activity in Texas declines when expected future oil price volatility is higher. \citet{GulenIon2016} document a strong 
negative relationship between policy uncertainty and firm-level capital investment. This relationship is more pronounced among firms with 
greater investment irreversibility \citep{GulenIon2016}. \citet{KimKung2017} report a consistent finding: following an increase in economic 
uncertainty, investment falls more at firms that use less redeployable capital. Uncertainty shapes not only firm-level decisions but also the 
overall market structure and economic activity. 

Despite these advances, much of the recent literature treats firms as independent decision-makers and often simplifies or omits strategic 
interaction among competing firms. As a result, these models offer limited insight into how firms jointly determine entry timing when both 
competition and uncertainty are present. A strand of the literature stresses that investment decisions are driven not only by immediate 
returns but also by their strategic effects on competitors and market structure. \citet{FudenbergTirole1984} show that firms may use 
investment and strategic commitments to influence rivals’ behavior, highlighting the strategic nature of investment decisions in competitive 
markets. Similarly, \citet{AndersonEngers1994} show that firms’ entry timing is strategically interdependent, as pre-entry investment can 
affect rivals’ incentives and, in turn, their entry timing. \citet{DewitLeahy2006} highlight the trade-off between leadership and flexibility, 
showing how early investment can create strategic advantages while demand disturbances incentivize delaying investment. \citet{Etro2008} 
emphasizes leadership's strategic role, showing that first-mover advantages can influence firms’ competitive behavior and entry decisions. 
This paper contributes to this literature by explicitly modeling strategic interaction among competing firms in a demand-disturbance 
environment. Early entrants may gain strategic advantages, but they must act before adverse demand shocks are resolved. In contrast, 
firms that delay entry benefit from resolved adverse demand (Cournot) but risk losing strategic positioning or leadership status 
(Stackelberg). This trade-off remains central to current models of entry and competition.

The international business literature has developed a more nuanced understanding of firms’ location choices, with recent studies 
highlighting firm heterogeneity, organizational structure, and global production networks. \citet{Helpman1984} offers a foundational framework 
for multinational firms’ location choices, while \citet{RamondoEtAl2015} document global patterns of multinational production and its close 
ties to international trade. \citet{BelderbosEtAl2008} present a theoretical model showing that multinational firms’ R\&D location decisions 
depend not only on technology sourcing and knowledge spillovers but also on strategic interactions with competitors. 

Entry timing plays an important role in firms' strategies and the resulting equilibrium quantities. However, decisions about when to enter 
foreign markets are often treated as given rather than as strategic choices, leaving little understanding of how location and timing interact 
under uncertainty. This paper addresses that gap by developing a theoretical framework in which competing firms jointly choose both when 
to enter (early or late) and where (domestic or foreign). 

Game-theoretic approaches examine how firms make sequential decisions in response to demand shocks and strategic interactions (see, 
for example, \citet{Etro2008}, \citet{LeeMuminov2021}, and \citet{HoffmannRotaGraziosi2020}). In these settings, mixed strategies arise naturally 
when no single action strictly dominates. Although recent literature provides important insights into strategic commitment, uncertainty, 
multinational production, and information acquisition, these topics have largely developed in parallel. Entry models focus mainly on timing 
\citep{FudenbergTirole1984,AndersonEngers1994,DewitLeahy2006,Etro2008}, whereas international business models emphasize location choice 
\citep{Helpman1984,AntrasYeaple2014,BernardEtAl2018,RamondoEtAl2015}. 
Timing models \citep{HamiltonSlutsky1990,AndersonEngers1992,AndersonEngers1994} treat location as fixed, while location models 
\citep{HorstmannMarkusen1992} treat entry timing as static and exogenous. Consequently, our understanding of how firms jointly determine 
entry timing and production location in a competitive environment with demand shocks remains limited.

We develop a two-period framework in which firms simultaneously decide whether to enter early or delay, whether to produce domestically 
or abroad, and how much to produce after demand disturbances are resolved. The analysis assumes a duopoly with linear demand and 
cost functions, which can be extended to more than two firms. Firms may enter in period one to gain a first-mover advantage or delay 
entry when demand disturbances are adverse. The model unifies timing decisions, location choices, and oligopolistic competition within 
a game-theoretic framework. This paper contributes a model of strategic interaction over time (dynamic interaction) and across markets 
(domestic and foreign).

The closed symmetric and asymmetric pure and mixed strategy equilibria yield several key results. First, the model identifies conditions 
under which firms choose to enter in period one or two, in the domestic or foreign market. Second, the model identifies equilibrium 
outcomes by ruling out non-equilibrium situations across all scenarios. Third, the model introduces probabilities over the timing and 
location of firm entry, employs mixed strategies, and identifies plausible equilibria under these probability assumptions. 

The remainder of the paper is organized as follows. \Cref{sec::model} introduces the model and derives the observations and propositions. 
\Cref{sec:discussion} discusses the intuition behind these results. \Cref{sec:conclusion} concludes.

\section{Model and Analysis}
\label{sec::model}

We consider a game consisting of two firms seeking to maximize their
individual profits. Each simultaneously commits to enter either the
foreign or domestic market in period $1$ or $2$, so that their pure
strategies can be represented as $S=\{d_{1},d_{2},f_{1},f_{2}\}$.
Based on these choices, the firms will produce quantities $q_{1},q_{2}$
optimizing their profits according to Stackelberg conditions if they
enter in different periods or Cournot conditions if they enter in
the same period. 

Writing $Q=q_{1}+q_{2}$, we assume linear demand functions $p_{1}(Q)=\lambda-Q+\mu$
and $p_{2}(Q)=\lambda-Q$ where $\lambda>0$ and the parameter $\mu$ serves 
to differentiate time period incentives. (There is no loss of generality in assuming that 
the linear coefficient is $1$ since we can always adjust units of currency.) Note that $p_{1}$
and $p_{2}$ are assumed to depend only on the quantities the firms
ultimately choose to produce, regardless of their respective timing
and location decisions. The profit for firm $i$ in period $j$ is
$\Pi^{d}_{ij}(q_{1},q_{2})=q_{i}p_{j}(Q)-C(q_{i})$ for domestic production
and $\Pi^{f}_{ij}(q_{1},q_{2})=q_{i}p_{j}(Q)-G(q_{i})$ for foreign
production, with $C(q)=\delta q+c$ the domestic production cost and
$G(q)=\varphi q+s$ the foreign production cost. Here $\delta,\varphi,c,s>0$
and we will assume that the marginal foreign production cost is greater
than the marginal domestic production cost; if not, just interchange
``foreign'' and ``domestic'' in the ensuing. 

In order for there ever to be a reason to produce abroad, we
assume further that $c>s$. But then we can add $s$ to the profit
function in all markets and periods for both firms without changing
the incentive structure, so there is no loss of generality in taking
$s=0$ henceforth and interpreting $c$ as the additional sunk cost associated 
with domestic production. Writing $\chi_{d}(m)$ for the indicator
of domestic production and $\chi_{1}(j)$ for the indicator
of period $1$ market entrance, the profit function\footnote{Profit functions 
and quantities depend on firm, time, location, and
Stackelberg/Cournot conditions and will be variously decorated to
emphasize the relevant inputs with an eye to readability rather than
consistency.} given competitor output $q_{0}$ is of the form 
\begin{equation}
\label{eq:gen-profit}
\begin{aligned}
    \Pi(q;q_{0},m,j)&=q\big(\lambda-q-q_{0}+\mu\chi_{1}(j)\big)-\big(\varphi+(\delta-\varphi)\chi_{d}(m)\big)q+c\chi_{d}(m)\big)\\
     &=-q^{2}+\big[\lambda-q_{0}+\mu\chi_{1}(j)-\varphi+(\varphi-\delta)\chi_{d}(m)\big]q-c\chi_{d}(m).
\end{aligned}
\end{equation}
This parabola opens downward and has roots at $r\pm\sqrt{r^{2}-c\chi_{d}(m)}$
where $r=\frac{1}{2}(\lambda-q_{0}+\mu\chi_{1}(j)-\varphi+(\varphi-\delta)\chi_{d}(m))$.
Thus, in order for domestic production to be profitable in period
$2$ for some $q,q_{0}>0$, it is necessary that $r,r^{2}-c>0$ when
$m=d$, hence $\lambda-\delta>q_{0}$ and thus $(\lambda-\delta)^{2}>4c$.
(Subsequent restrictions will ensure potential profitability
for period $1$ domestic production as well.) Likewise, in
order for foreign production to be profitable, we must have $r>0$
when $m=f$, hence $\lambda-\varphi>\max\{-\mu, 0\}$. By continuity, there
will be some $q_{0}>0$ satisfying the stated requirements for positivity
of $q$ when these conditions obtain.

Anticipating additional constraints to ensure that all quantities and profits are positive under both 
Stackelberg and Cournot conditions, we restrict our attention to regions of parameter space with
\begin{gather}
0<\delta<\varphi<\frac{\lambda+\delta}{2},\nonumber \\
\frac{2\varphi-\lambda-\delta}{2}<\mu<\frac{\lambda-3\varphi+2\delta}{2},\label{eq:param-constraints}\\
0<c<\min\left\{\frac{(\lambda+2\varphi-3\delta-2\mu)^{2}}{16},\frac{(\lambda-\delta+2\mu)^{2}}{8},
\frac{(\lambda-\delta-2\mu)^{2}}{16},\frac{(\lambda-\varphi+\mu)^{2}}{9},\frac{(\lambda-\varphi)^{2}}{9}\right\}.\nonumber 
\end{gather}
Observe that $2\varphi-\lambda-\delta=2\left(\varphi-\frac{\lambda+\delta}{2}\right)<0$ and 
$\delta=1$, $\lambda=5$, $\varphi=2$ is an example of admissible parameter values with $\lambda-3\varphi+2\delta>0$, 
so there are situations where $\mu$ can take positive or negative values, corresponding to period $1$ entrance conferring 
either demand premium or adverse demand shock.

Note too that when maxima are attained at negative quantities, the profit
function decreases on $q\geq0$, so producing any positive quantity
is worse than producing none at all. One could consider other parameter
values and just take the relevant quantities to be $0$ for times
and locations assuring a loss at positive production, but the problem
is most interesting when all four options have some a priori attraction.
The ensuing analysis shows precisely when negative optimal quantities
or profits occur.

For notational and computational convenience, we introduce the auxiliary variables 
\[
\gamma=\frac{\varphi-\delta}{2},\qquad \eta=\frac{\lambda-\varphi}{2},\qquad \nu=\eta+\mu,\qquad \omega=\frac{\lambda+\varphi}{4}.
\]
The following lemma provides some useful bounds on the parameters that will allow us to verify the positivity claims in the 
preceding paragraph. It also establishes some facts about the geometry of 
$S:=\big\{(c,\delta,\lambda,\mu,\varphi)\in\mathbb{R}^{5}:\,\eqref{eq:param-constraints}\text{ holds}\big\}_{\vphantom{|}}$.

\begin{Lemma}
\label{lem:param-bounds} If $(c,\delta,\lambda,\mu,\varphi)\in S$, then $0<\gamma<\eta<2(\omega-\gamma)$, 
$\gamma<\nu<2(\eta-\gamma)$, and 
$0<c<\min\{\frac{(2\eta+3\gamma-\nu)^{2}}{4},\frac{(\gamma+\nu)^{2}}{2},\frac{(2\eta+\gamma-\nu)^{2}}{4}, 
\frac{(\eta+\nu)^{2}}{9},\frac{4\eta^{2}}{9}\}$.
Moreover, $S$ is unbounded, open, and connected. In particular, it has full affine dimension.
\end{Lemma}

\begin{proof}
The first inequality is because $\delta<\varphi<\frac{\lambda+\delta}{2}$ implies $0<\gamma<\eta$, and 
$2\omega-2\gamma-\eta=\delta>0$. 
For the second, we have $\nu=\eta+\mu>\frac{\lambda-\varphi}{2}+\frac{2\varphi-\lambda-\delta}{2}=\gamma$ and 
$2\eta-2\gamma-\nu=\frac{\lambda-3\varphi+2\delta}{2}-\mu>0$.

The bounds on $c$ are just rewriting those from \eqref{eq:param-constraints} in the transformed coordinates:
$2\eta+3\gamma-\nu=\frac{\lambda-\varphi}{2}+\frac{3\varphi-3\delta}{2}-\mu=\frac{\lambda+2\varphi-3\delta-2\mu}{2}$; 
$\gamma+\nu=\frac{\lambda-\delta+2\mu}{2}$; $2\eta+\gamma-\nu=\frac{\lambda-\delta-2\mu}{2}$; 
$\eta+\nu=\lambda-\varphi+\mu$; and $4\eta^2=\lambda-\varphi$.

Finally, if $(c,\delta,\lambda,\mu,\varphi)$ satisfy the given constraints,
then so do $(t^{2}c,t\delta,t\lambda,t\mu,t\varphi)$ for any $t>0$. Since
$S$ is nonempty---it contains $(1,2,14,-1,6)$, for instance---it is therefore unbounded. 
It's open since all inequalities are strict and involve continuous functions of the parameters, 
and this in turn implies that $\dim_{\text{aff}}(S)=5$.
Path-connectedness, which is equivalent to connectedness for open subsets of $\mathbb{R}^{n}$, 
can be seen by noting that the constraints on $(\delta,\lambda,\mu,\varphi)$ 
are linear and thus define a convex domain. Thus if $\mathbf{v}_{1},\mathbf{v}_2\in S$, then the 
$(\delta,\lambda,\mu,\varphi)$-coordinates of $\mathbf{v}(t)=(1-t)\mathbf{v}_{1}+t\mathbf{v}_2$ 
still satisfy the first two lines of \eqref{eq:param-constraints} for all $0\leq t\leq 1$. 
As the upper bound on $c$ is a continuous and strictly positive function of 
$(\delta,\lambda,\mu,\varphi)$ and the line segment parameterized by $\mathbf{v}(t)$ 
is compact, there exists a uniform lower bound $\varepsilon>0$ on this function along 
the segment. Choosing $0<c^\ast<\min\{\varepsilon, c_1, c_2\}$ with $c_k$ the 
$c$-coordinate of $\mathbf{v}_k$ and writing $\mathbf{v}_{k}^\ast$ for the vector formed 
from $\mathbf{v}_{k}$ by replacing $c_k$ with $c^\ast$, we see that the polygonal 
curve with successive vertices $\mathbf{v}_{1}$, $\mathbf{v}_{1}^\ast$, $\mathbf{v}_{2}^\ast$, $\mathbf{v}_{2}$ 
forms a path from $\mathbf{v}_{1}$ to $\mathbf{v}_{2}$ lying entirely within $S$.
\end{proof}

\begin{figure}[H]
    \centering

    \begin{minipage}[b]{0.48\textwidth}
        \centering
        \includegraphics[width=\textwidth,trim={0 130 0 0},clip]{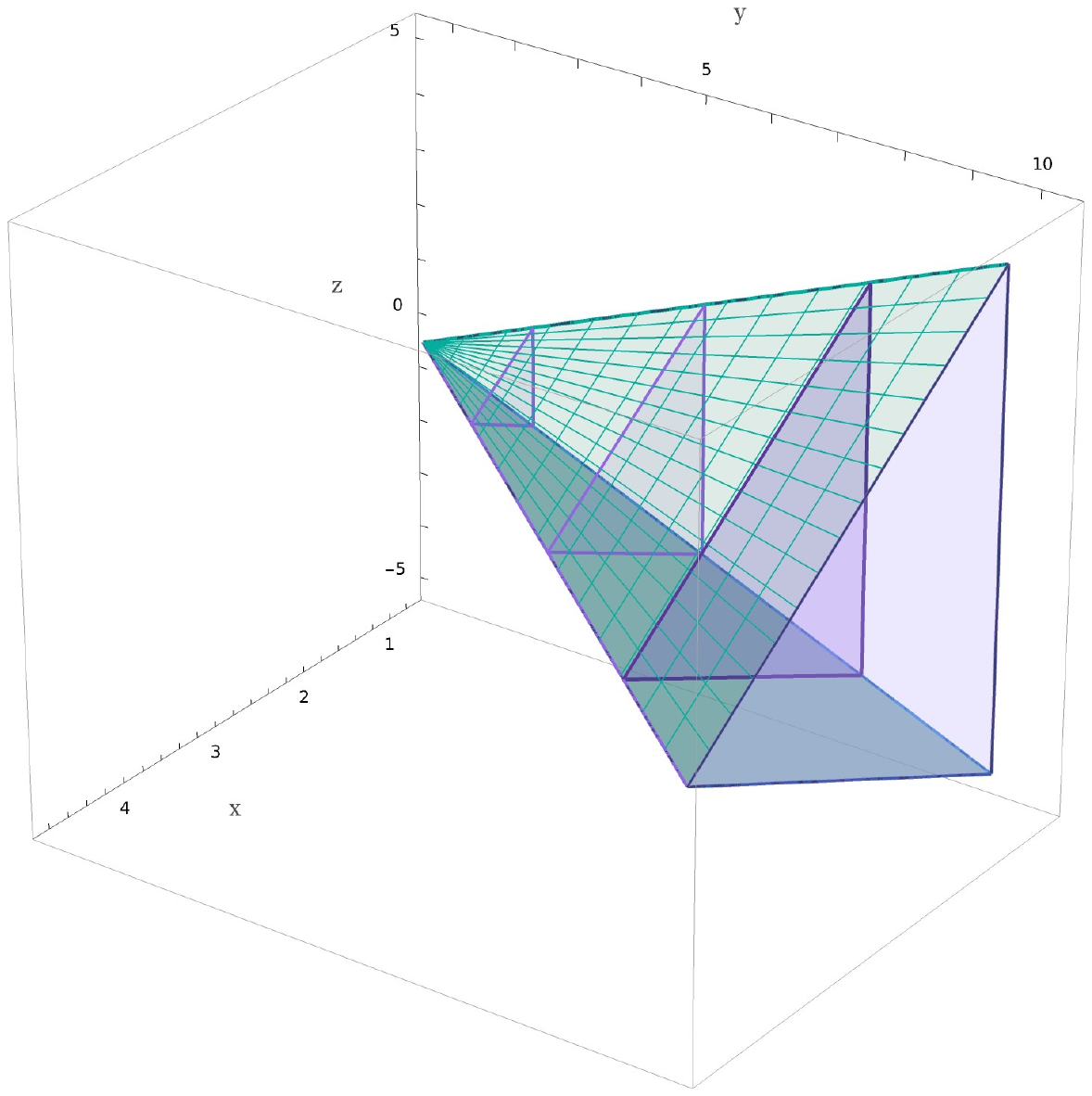}
        \par\smallskip
        (a) Convex base
    \end{minipage}
    \hfill
    \begin{minipage}[b]{0.48\textwidth}
        \centering
        \includegraphics[width=\textwidth,trim={0 130 0 0},clip]{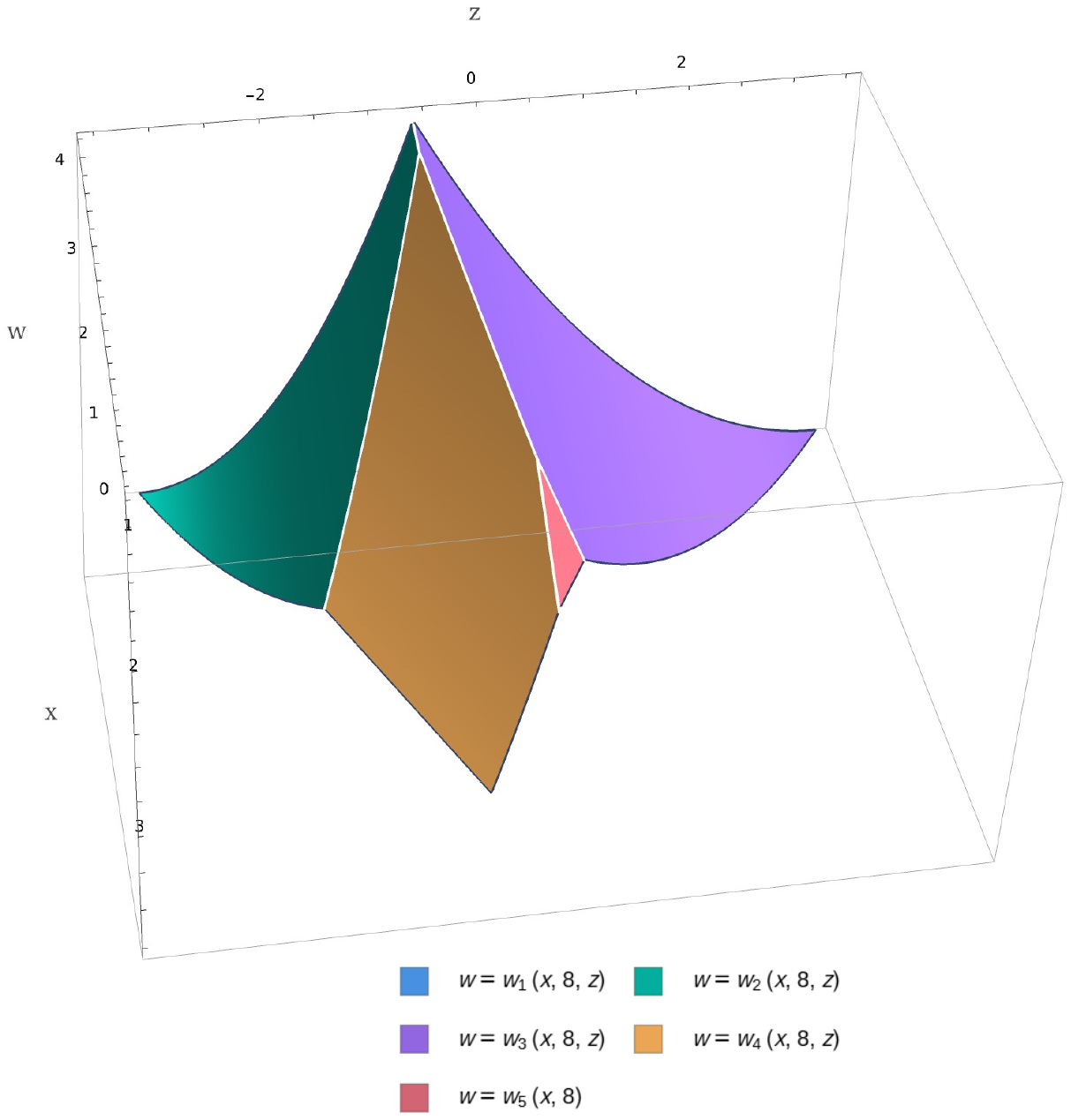}
        \par\smallskip
        (b) Quadratic upper envelope
    \end{minipage}

    \caption{
    Parameter space in normalized coordinates
    $x=\varphi/\delta$, $y=\lambda/\delta$,
    $z=\mu/\delta$, and $w=c/\delta^2$.\\
    Panel (a) depicts the closure of the admissible base region
    within the displayed plotting window:
    $1 \leq y \leq 10$,
    $1 \leq x \leq (2y+3)/5$, and
    $(2x-y-1)/2 \leq z \leq (y-3x+2)/2$.\\
    Panel (b) illustrates the admissible upper bound on $w$
    along the cross-section $y=8$ highlighted in panel (a):
    $0 < w < \min\{w_1,w_2, w_3, w_4,w_5\}$,
    where
    $w_1(x,8,z)=(2x+5-2z)^2/16$,
    $w_2(x,8,z)=(7+2z)^2/8$,
    $w_3(x,8,z)=(7-2z)^2/16$,
    $w_4(x,8,z)=(8-x+z)^2/9$, and
    $w_5(x,8)=(8-x)^2/9$.
    The constraint $w_1$ is not active anywhere on this
    cross-section and so does not appear in the envelope.
    }
    \label{fig:param-space}
\end{figure}

\pagebreak

Now, if one firm enters in period $1$ and the other in period $2$,
then the latter will know the quantity that the former chose to produce.
The firm entering in period $1$ is then the Stackelberg leader and
the firm entering in period $2$ the Stackelberg follower. Given the
leader's quantity, $q_{L}$, the follower determines the quantity
$q_{F}$ that they will produce. If both enter in the same period,
they will each produce quantities according to the dynamics of Cournot
competition. Each of these terms depend on the market as well so that,
for example, $q_{fF}$ denotes the follower's quantity if they opt
for foreign production and $q_{dC}$ denotes the Cournot quantity
for domestic production.
\begin{Proposition}
\label{prop:Stackelberg} If the firms enter the market in different
periods, the Stackelberg leader and follower will produce positive
quantities and have positive payoffs given by the following table.
\vspace{-1.2em}
\center
\[
\begin{array}{|c|c|c|}
\hline
&
\textnormal{Follower Foreign}
&
\textnormal{Follower Domestic}\\
\hline
\begin{array}{c}
\textnormal{Leader}\\[-0.1em]
\textnormal{Foreign}
\end{array}
&
\begin{array}{c}
\\[-3mm]
\Pi_L = \tfrac{1}{2}\nu^2,\\
\Pi_F =\tfrac{1}{4}(2\eta-\nu)^2
\\[2mm]
\end{array}
&
\begin{array}{c}
\\[-3mm]
\Pi_L = \tfrac{1}{2}(\nu-\gamma)^2,\\
\Pi_F = \tfrac{1}{4}(2\eta+3\gamma-\nu)^2-c
\\[2mm]
\end{array}
\\
\hline
\begin{array}{c}
\textnormal{Leader}\\[-0.1em]
\textnormal{Domestic}
\end{array}
&
\begin{array}{c}
\\[-3mm]
\Pi_L = \tfrac{1}{2}(\nu+2\gamma)^2-c,\\
\Pi_F =\tfrac{1}{4}(2\eta-2\gamma-\nu)^2
\\[2mm]
\end{array}
&
\begin{array}{c}
\\[-3mm]
\Pi_L = \tfrac{1}{2}(\nu+\gamma)^2-c,\\
\Pi_F = \tfrac{1}{4}(2\eta+\gamma-\nu)^2-c
\\[2mm]
\end{array}
\\
\hline
\end{array}
\]
\end{Proposition}
\smallskip
\begin{proof}
According to \eqref{eq:gen-profit}, given that the leader
has produced quantity $q_{L}$, if the follower has chosen to enter
the foreign market, their payoff will be
\[
\Pi_{fF}(q_{fF})=-q^{2}_{fF}+(\lambda-q_{L}-\varphi)q_{fF},
\]
which has $\Pi_{fF}'(q_{fF})=-2q_{fF}+\lambda-q_{L}-\varphi$, $\Pi_{fF}''(q_{fF})=-2<0$
and thus is maximized at $q^{\ast}_{fF}=\frac{\lambda-q_{L}-\varphi}{2}$.
If they chose to enter the domestic market, the payoff will be 
\[
\Pi_{dF}(q_{dF})=-q^{2}_{dF}+(\lambda-q_{L}-\delta)q_{dF}-c,
\]
which is maximized when $q^{\ast}_{dF}=\frac{\lambda-q_{L}-\delta}{2}$.

The leader therefore anticipates a demand function of 
\[
p_{1}(q_{L}+q^{\ast}_{fF})=\lambda-q_{L}-\frac{\lambda-q_{L}-\varphi}{2}+\mu=\frac{\varphi+\lambda-q_{L}}{2}+\mu
\]
if the follower commits to foreign production and 
\[
p_{1}(q_{L}+q^{\ast}_{dF})=\lambda-q_{L}-\frac{\lambda-q_{L}-\delta}{2}+\mu=\frac{\delta+\lambda-q_{L}}{2}+\mu
\]
if the follower commits to domestic production.

In the first case, the leader's profit for foreign production is 
\[
\Pi_{fL}(q_{fL})=q_{fL}\left(\frac{\varphi+\lambda-q_{fL}}{2}+\mu\right)-\varphi q_{fL}=-\frac{q^{2}_{fL}}{2}+\left(\mu+\frac{\lambda-\varphi}{2}\right)q_{fL},
\]
which is maximized at $q^{\ast}_{fL}=\mu+\frac{\lambda-\varphi}{2}=\nu$,
and their profit for domestic production is 
\begin{align*}
\Pi_{dL}(q_{dL}) & =q_{dL}\left(\frac{\varphi+\lambda-q_{dL}}{2}+\mu\right)-(\delta q_{dL}+c)\\
 & =q_{dL}\left(\frac{2\gamma+\delta+\lambda-q_{dL}}{2}-\delta+\mu\right)-c\\
 & =-\frac{q^{2}_{dL}}{2}+\left(\mu+\gamma+\frac{\lambda-\delta}{2}\right)q_{dL}-c,
\end{align*}
which is maximized at $q^{\ast}_{dL}=\mu+\gamma+\frac{\lambda-\delta}{2}=\nu+2\gamma$.
Substituting these values into $q^{\ast}_{fF}=\frac{\lambda-q_{L}-\varphi}{2}=\eta-\frac{q_{L}}{2}$
shows that when the follower enters the foreign market the quantities are given by
\[
(q^{\ast}_{fL},q^{\ast}_{fF}) =\left(\nu,\tfrac{1}{2}(2\eta-\nu)\right),\qquad
(q^{\ast}_{dL},q^{\ast}_{fF})=\left(\nu+2\gamma,\tfrac{1}{2}(2\eta-2\gamma-\nu)\right).
\]

Similarly, if the follower commits to domestic production, the leader's
profit for foreign production is 
\begin{align*}
\Pi_{fL}(q_{fL}) & =q_{fL}\left(\frac{\delta+\lambda-q_{fL}}{2}+\mu\right)-\varphi q_{fL}\\
& =q_{fL}\left(\frac{\varphi-2\gamma+\lambda-q_{fL}}{2}+\mu-\varphi\right)\\
 & =-\frac{q^{2}_{fL}}{2}+\left(\mu-\gamma+\frac{\lambda-\varphi}{2}\right)q_{fL},
\end{align*}
which is maximized at $q^{\ast}_{fL}=\mu-\gamma+\frac{\lambda-\varphi}{2}=\nu-\gamma$,
and their profit for domestic production is 
\begin{align*}
\Pi_{dL}(q_{dL}) & =q_{dL}\left(\frac{\delta+\lambda-q_{dL}}{2}+\mu\right)-(\delta q_{dL}+c)\\
 & =-\frac{q^{2}_{dL}}{2}+\left(\mu+\frac{\lambda-\delta}{2}\right)q_{dL}-c,
\end{align*}
which is maximized at $q^{\ast}_{dL}=\mu+\frac{\lambda-\delta}{2}=\nu+\gamma$.
Substituting these values into $q^{\ast}_{dF}=\frac{\lambda-q_{L}-\delta}{2}=\eta+\gamma-\frac{q_{L}}{2}$
shows that when the follower enters the domestic market the quantities
are given by 
\[
(q^{\ast}_{fL},q^{\ast}_{dF}) =\left(\nu-\gamma,\tfrac{1}{2}(2\eta+3\gamma-\nu)\right),
\qquad(q^{\ast}_{dL},q^{\ast}_{dF})=\left(\nu+\gamma,\tfrac{1}{2}(2\eta+\gamma-\nu)\right).
\]
These quantities are all positive since $\nu,\gamma>0$, $\nu-\gamma=\mu-\frac{2\varphi-\lambda-\delta}{2}>0$, and 
$2\eta+3\gamma-\nu>2\eta+\gamma-\nu>2\eta-\nu>2\eta-2\gamma-\nu>0$ by \Cref{lem:param-bounds}.

Since the follower's profit function at its maximum is of the form
$\Pi_{F}(q^{\ast}_{F})=-(q^{\ast}_{F})^{2}+2(q^{\ast}_{F})^{2}-c\chi_{d}(m)=(q^{\ast}_{F})^{2}-c\chi_{d}(m)$
and the leader's profit function at its maximum is 
$\Pi(q^{\ast}_{L})=-\frac{1}{2}(q^{\ast}_{L})^{2}+(q^{\ast}_{L})^{2}-c\chi_{d}(m)=\frac{1}{2}(q^{\ast}_{L})^{2}-c\chi_{d}(m)$,
the Stackelberg payoffs are as asserted. \Cref{lem:param-bounds} and the fact that $2\gamma+\nu>\gamma+\nu>0$ 
shows that all profits are positive.
\end{proof}

If the firms both decide to enter in the same period, then, since
our parameter constraints ensure all profit functions are maximized
in a regime with $q_{1},q_{2}>0$, they will continue producing until
their marginal profits cease to be positive, so the subgame equilibrium
is computed by setting the derivatives of the respective profit functions
to $0$. By symmetry, we need only consider six possible values of
$(\Pi_{1},\Pi_{2})$, corresponding to two time periods, each with
one foreign and one domestic, two foreign, or two domestic. These
Cournot payoffs are summarized in the following proposition.
\begin{Proposition}
\label{prop:Cournot} If the firms enter the market in the same period,
both will produce positive quantities and net positive payoffs given
by the table below.
\begin{center}
\resizebox{\textwidth}{!}{$
\begin{array}{|c|c|c|c|}
\hline
&
\textnormal{Domestic, Foreign}
&
\textnormal{Domestic, Domestic}
&
\textnormal{Foreign, Foreign}\\
\hline
\textnormal{Period 1}
&
\begin{array}{c}
\\[-3mm]
\Pi_1 = \frac{1}{9}(\eta+4\gamma+\nu)^{2}-c,\\
\Pi_2 = \frac{1}{9}(\eta-2\gamma+\nu)^{2}
\\[2mm]
\end{array}
&
\begin{array}{c}
\\[-3mm]
\Pi_1 = \frac{1}{9}(\eta+2\gamma+\nu)^{2}-c,\\
\Pi_2 = \frac{1}{9}(\eta+2\gamma+\nu)^{2}-c 
\\[2mm]
\end{array}
&
\begin{array}{c}
\\[-3mm]
\Pi_1 = \frac{1}{9}(\eta+\nu)^{2},\\
\Pi_2 = \frac{1}{9}(\eta+\nu)^{2}
\\[2mm]
\end{array}
\\
\hline
\textnormal{Period 2}
&
\begin{array}{c}
\\[-3mm]
\Pi_1 = \frac{4}{9}(\eta+2\gamma)^{2}-c,\\
\Pi_2 = \frac{4}{9}(\eta-\gamma)^{2}
\\[2mm]
\end{array}
&
\begin{array}{c}
\\[-3mm]
\Pi_1 = \frac{4}{9}(\eta+\gamma)^{2}-c,\\
\Pi_2 = \frac{4}{9}(\eta+\gamma)^{2}-c 
\\[2mm]
\end{array}
&
\begin{array}{c}
\\[-3mm]
\Pi_1 = \frac{4}{9}\eta^{2},\\
\Pi_2 = \frac{4}{9}\eta^{2}
\\[2mm]
\end{array}
\\
\hline
\end{array}$}
\end{center}
\end{Proposition}

\begin{proof}
In period $1$, the profit function is $\Pi_{i}(q_{1},q_{2})=q_{i}(\lambda-q_{1}-q_{2}+\mu)-[\varphi+(\delta-\varphi)\chi_{d}(m_{i})]q_{i}-c\chi_{d}(m_{i})$,
so that
\begin{align*}
\frac{\partial\Pi_{1}}{\partial q_{1}}(q_{1},q_{2}) & =-2q_{1}-q_{2}+\lambda+\mu-\varphi+(\varphi-\delta)\chi_{d}(m_{1}),\\
\frac{\partial\Pi_{2}}{\partial q_{2}}(q_{1},q_{2}) & =-2q_{2}-q_{1}+\lambda+\mu-\varphi+(\varphi-\delta)\chi_{d}(m_{2}).
\end{align*}
Setting these quantities to $0$ gives 
\begin{align*}
q_{1} & =\frac{-q_{2}+\lambda+\mu-\varphi+(\varphi-\delta)\chi_{d}(m_{1})}{2},\\
q_{2} & =\frac{-q_{1}+\lambda+\mu-\varphi+(\varphi-\delta)\chi_{d}(m_{2})}{2}.
\end{align*}
If both firms produce in the same market, symmetry dictates that $q_{1}=q_{2}=q_{mC}$,
leading to the solution 
\[
q_{mC}=\frac{\lambda+\mu-\varphi+(\varphi-\delta)\chi_{d}(m)}{3}.
\]
Specifically, 
\[
q_{dC}=\frac{\lambda-\delta+\mu}{3}=\frac{\eta+2\gamma+\nu}{3}\text{ and }
q_{fC}=\frac{\lambda-\varphi+\mu}{3}=\frac{\eta+\nu}{3}.
\]

If firm $1$ produces domestically and firm $2$ abroad, we solve
\begin{align*}
-2q_{1}-q_{2}+\lambda+\mu-\delta & =0\\
-2q_{2}-q_{1}+\lambda+\mu-\varphi & =0
\end{align*}
by subtracting twice the first equation from the second to get $3q_{1}-\lambda-\mu-\varphi+2\delta=0,$
and thus 
\[
q_{1}=\frac{\lambda-2\delta+\varphi+\mu}{3}=\frac{\eta+4\gamma+\nu}{3}.
\]
Substituting this into the first yields 
\[
q_{2}=\lambda+\mu-\delta-2\left(\frac{\lambda+\mu+\varphi-2\delta}{3}\right)=\frac{\lambda+\mu+\delta-2\varphi}{3}=\frac{\eta-2\gamma+\nu}{3}.
\]
The first three quantities are positive since $\eta,\gamma,\nu>0$, and the fourth is positive since $\eta-\gamma,\nu-\gamma>0$.

Plugging these values into the appropriate profit functions, we see that in period $1$ the firms net
\begin{align*}
\Pi^{1}_{d,f}(q_{1},q_{2})&=q_{1}\left(\lambda+\mu-\delta-(q_{1}+q_{2})\right)-c=\left(\frac{\lambda+\mu+\varphi-2\delta}{3}\right)^{2}-c\\
&=\frac{1}{9}(\eta+4\gamma+\nu)^{2}-c,
\\[6pt]
\Pi^{2}_{d,f}(q_{1},q_{2})&=q_{2}\left(\lambda+\mu-\varphi-(q_{1}+q_{2})\right)=\left(\frac{\lambda+\mu+\delta-2\varphi}{3}\right)^{2}\\
&=\frac{1}{9}(\eta-2\gamma+\nu)^{2},\\
\displaybreak\\
\Pi^{1}_{d,d}(q_{dC},q_{dC})&=\Pi^{2}_{d,d}(q_{dC},q_{dC})=q_{dC}\left(\lambda+\mu-\delta-2q_{dC}\right)-c=\left(\frac{\lambda+\mu-\delta}{3}\right)^{2}-c\\
&=\frac{1}{9}(\eta+2\gamma+\nu)^{2}-c,
\\[6pt]
\Pi^{1}_{f,f}(q_{fC},q_{fC})&=\Pi^{2}_{f,f}(q_{fC},q_{fC})=q_{fC}\left(\lambda+\mu-\varphi-2q_{fC}\right)=\left(\frac{\lambda+\mu-\varphi}{3}\right)^{2}\\
&=\frac{1}{9}(\eta+\nu)^{2}.
\end{align*}
Taking $\mu=0$ (or $\nu=\eta$) yields the corresponding quantities/profits in period $2$; the equilibrium quantities are all 
seen to be positive in this case by the bounds from \Cref{lem:param-bounds}. 
As the expressions being squared in period $1$ are all at least $\eta+\nu>0$ and those in period $2$ are at least $\eta>0$, 
\Cref{lem:param-bounds} certifies that all profits are positive as well.
\end{proof}

Combining \Cref{prop:Stackelberg,prop:Cournot}
yields the following $4\times4$ payoff matrix for the general game.
The rows represent firm $1$'s strategies under $d_{1},d_{2},f_{1},f_{2}$
and the columns firm $2$'s; since the game is symmetric, it suffices
to list firm $1$'s payoffs only.
\[
P=\begin{bmatrix}
\tfrac{1}{9}(\eta+2\gamma+\nu)^2-c
&
\tfrac{1}{2}(\nu+\gamma)^2-c
&
\tfrac{1}{9}(\eta+4\gamma+\nu)^2-c
&
\tfrac{1}{2}(\nu+2\gamma)^2-c
\\[3mm]
\tfrac{1}{4}(2\eta+\gamma-\nu)^2-c
&
\tfrac{4}{9}(\eta+\gamma)^2-c
&
\tfrac{1}{4}(2\eta+3\gamma-\nu)^2-c
&
\tfrac{4}{9}(\eta+2\gamma)^2-c
\\[3mm]
\tfrac{1}{9}(\eta-2\gamma+\nu)^2
&
\tfrac{1}{2}(\nu-\gamma)^2
&
\tfrac{1}{9}(\eta+\nu)^2
&
\tfrac{1}{2}\nu^2
\\[3mm]
\tfrac{1}{4}(2\eta-2\gamma-\nu)^2
&
\tfrac{4}{9}(\eta-\gamma)^2
&
\tfrac{1}{4}(2\eta-\nu)^2
&
\tfrac{4}{9}\eta^2
\end{bmatrix}.
\]

\noindent For ease of reference, we also record the corresponding
quantities for firm 1:
\[
Q=\begin{bmatrix}
\tfrac{1}{3}(\eta+2\gamma+\nu)
&
\nu+\gamma
&
\tfrac{1}{3}(\eta+4\gamma+\nu)
&
\nu+2\gamma
\\[3mm]
\tfrac{1}{2}(2\eta+\gamma-\nu)
&
\tfrac{2}{3}(\eta+\gamma)
&
\tfrac{1}{2}(2\eta+3\gamma-\nu)
&
\tfrac{2}{3}(\eta+2\gamma)
\\[3mm]
\tfrac{1}{3}(\eta-2\gamma+\nu)
&
\nu-\gamma
&
\tfrac{1}{3}(\eta+\nu)
&
\nu
\\[3mm]
\tfrac{1}{2}(2\eta-2\gamma-\nu)
&
\tfrac{2}{3}(\eta-\gamma)
&
\tfrac{1}{2}(2\eta-\nu)
&
\tfrac{2}{3}\eta
\end{bmatrix}.
\]

In order to identify and characterize the pure equilibria, we begin by ruling out several asymmetric candidates, then turn to 
the remaining asymmetric possibilities, and then treat the four symmetric ones. When describing regions where the equilibria 
occur, it is to be understood that we are always restricting our attention to parameters in $S$.

\begin{Proposition}
The asymmetric profiles $(d_1,d_2)$, $(d_1,f_2)$, $(d_2,f_1)$, $(f_1,f_2)$, and their transposes can never arise as pure-strategy Nash equilibria.
\end{Proposition}

\begin{proof}
By symmetry, we only need to worry about the first four profiles. Also, note that all expressions inside the squares in $P$ are  positive by our previous observations. 

Now for $(d_1,d_2)$ to be an equilibrium, we must have $P_{21}\geq P_{11}$ and $P_{12}\geq P_{22}$. The first of these is 
equivalent to $\frac{2\eta+\gamma-\nu}{2}\geq \frac{\eta+2\gamma+\nu}{3}$ or $4\eta\geq \gamma+5\nu$, and the second to 
$\frac{\nu+\gamma}{\sqrt{2}}\geq \frac{2\eta+2\gamma}{3}$ or $3\nu+3\gamma\geq 2\sqrt{2}(\eta+\gamma)$. 
But together they imply the contradiction
\[
\nu\leq\tfrac{4}{5}\eta-\tfrac{1}{5}\gamma<\tfrac{2\sqrt{2}}{3}\eta+(\tfrac{2\sqrt{2}}{3}-1)\gamma\leq\nu.
\]
Similarly, for $(d_1,f_2)$ to be an equilibrium, we must have $P_{41}\geq P_{31}$ and $P_{14}\geq P_{24}$, hence 
\[
\nu\leq\tfrac{4}{5}\eta-\tfrac{2}{5}\gamma<\tfrac{2\sqrt{2}}{3}\eta+(\tfrac{4\sqrt{2}}{3}-2)\gamma\leq\nu.
\]
For $(d_2,f_1)$, we need $P_{23}\geq P_{13}$ and $P_{32}\geq P_{42}$ and thus, using the fact that $\eta>\gamma$ 
so $x\eta+(1-x)\gamma$ is increasing in $x$,
\[
\nu\leq\tfrac{4}{5}\eta+\tfrac{1}{5}\gamma<\tfrac{2\sqrt{2}}{3}\eta+(1-\tfrac{2\sqrt{2}}{3})\gamma\leq\nu.
\]
Finally, we cannot have both $P_{34}\geq P_{44}$ and $P_{43}\geq P_{33}$, as this implies
\[
\nu \geq \tfrac{2\sqrt{2}}{3}\eta>\tfrac{4}{5}\eta\geq \nu.\qedhere
\]
\end{proof}

We now treat the remaining asymmetric cases. Note that the cost interval has the same width for both.

\begin{Proposition} \label{prop:pure-asym}
The profiles $(d_1,f_1)$ and $(f_1,d_1)$ are pure equilibria if and only if 
\[
5\nu\geq4\eta+\gamma\quad\text{and}\quad \frac{8\gamma(\eta+\nu)}{9}\leq c\leq\frac{8\gamma(\eta+\nu+2\gamma)}{9}.
\]
$(d_2,f_2)$ and $(f_2,d_2)$ are equilibria if and only if 
\[
3(\nu+2\gamma)\leq2\sqrt{2}(\eta+2\gamma)\quad\text{and}\quad
\frac{16\gamma\eta}{9}\leq c\leq\frac{16\gamma(\eta+\gamma)}{9}.
\]
\end{Proposition}

\begin{proof}
For $(d_1,f_1)$ to be a pure equilibrium, we must have that $P_{13}$ and $P_{31}$ are both columnwise maxima. 
$P_{13}\geq P_{23}$ is equivalent to $5\nu\geq 4\eta+\gamma$ and $P_{31}\geq P_{41}$ follows from it. Similarly, 
$P_{13}\geq P_{33}$ is equivalent to $9c\leq (\eta+4\gamma+\nu)^{2}-(\eta+\nu)^{2}=8\gamma(\eta+\nu+2\gamma)$ and 
$P_{31}\geq P_{11}$ is equivalent to $9c\geq(\eta+2\gamma+\nu)^{2}-(\eta-2\gamma+\nu)^{2}=8\gamma(\nu+\eta)$. 

To see that $P_{13}\geq P_{43}$ under the stated assumptions, observe that $5\nu\geq 4\eta\geq2\nu$ yields
\[
\frac{(\eta+4\gamma+\nu)^2}{9}-\frac{8\gamma(\eta+\nu+2\gamma)}{9}-\frac{(2\eta-\nu)^2}{4}
=\frac{(5\nu-4\eta)(8\eta-\nu)}{36}\geq0.
\]
Finally, 
\begin{align*}
36(P_{31}-P_{21})&\geq4[(\eta+\nu)-2\gamma]^{2}-9[(\eta+\nu)+(\eta+\gamma-2\nu)]^{2}+32\gamma(\eta+\nu)\\
&=16\gamma(\eta+\nu)+16\gamma^{2}-5(\eta+\nu)^{2}-18(\eta+\nu)(\eta+\gamma-2\nu)-9(\eta+\gamma-2\nu)^{2}\\
&=16\gamma(\eta+\nu+\gamma)-5(\eta+\nu)^{2}+9(2\nu-\eta-\gamma)(3\eta+\gamma)=:F(\nu).
\end{align*}
Since $\nu\leq2(\eta-\gamma)$, $F'(\nu)=34\gamma+44\eta-10\nu\geq54\gamma+24\eta>0$, hence 
$F(\nu)\geq F(\frac{4\eta+\gamma}{5})=\frac{360\eta\gamma+340\gamma^{2}}{25}>0$. This establishes the claim for the first 
equilibrium pair.

To see that we've correctly characterized when $(d_2,f_2)$ arises as an equilibrium, we begin by determining the conditions for 
$P_{24}$ to be the largest entry in its column. Arguing as above, the inequality $P_{24}\geq P_{14}$ is seen to be equivalent to 
$3(\nu+2\gamma)\leq2\sqrt{2}(\eta+2\gamma)$. 
Likewise, $P_{24}\geq P_{44}$ is equivalent to 
$c\leq\frac{4}{9}\left[4\gamma\eta+4\gamma^{2}\right]=\frac{16\gamma(\eta+\gamma)}{9}$. 
Finally, since $3\nu\leq 2\sqrt{2}\eta+(4\sqrt{2}-6)\gamma\leq 2\sqrt{2}\eta$, 
\[
P_{24}-P_{34}=\frac{4}{9}(\eta+2\gamma)^2-c-\frac{1}{2}\nu^2
\geq \frac{4}{9}(\eta+2\gamma)^2-\frac{16\gamma(\eta+\gamma)}{9}-\frac{1}{2}\nu^2 =\frac{4}{9}\eta^2-\frac{1}{2}\nu^2\geq 0.
\]

Next, $P_{42}\geq P_{22}$ is equivalent to $c\geq \frac{4}{9}\big[(\eta+\gamma)^2-(\eta-\gamma)^2\big]=\frac{16\gamma\eta}{9}$, rounding out the necessity claim. Next, $3(\nu+2\gamma)\leq2\sqrt{2}(\eta+2\gamma)$ implies 
$3(\nu+\gamma)\leq2\sqrt{2}(\eta+\gamma)$, which together with $c\geq\frac{16\gamma\eta}{9}$ gives
\[
P_{42}-P_{12}= \frac{4}{9}(\eta-\gamma)^2-\frac{1}{2}(\nu+\gamma)^2+c
\geq\frac{4}{9}(\eta-\gamma)^2-\frac{4}{9}(\eta+\gamma)^2+\frac{16\gamma\eta}{9}=0.
\]
Finally, using  $3\nu\leq2\sqrt{2}\eta$,
\[
2\sqrt{2}(\eta-\gamma)-3(\nu-\gamma)=2\sqrt{2}\eta-3\nu+(3-2\sqrt{2})\gamma
\geq (3-2\sqrt{2})\gamma>0,
\]
which is precisely the condition that $P_{42}\geq P_{32}$.
\end{proof}

Our next result addresses the symmetric pure-strategy equilibria.

\begin{Proposition} \label{prop:pure-sym}
$(d_1,d_1)$ is a pure equilibrium if and only if 
\[
5\nu\geq 4\eta-\gamma\quad\text{and}\quad 
c\leq\min\left\{\frac{8\gamma(\eta+\nu)}{9},\frac{(\eta+2\gamma+\nu)^2}{9}-\frac{(2\eta-2\gamma-\nu)^2}{4}\right\}.
\]
$(d_2,d_2)$ is a pure equilibrium if and only if 
\[
3(\nu+\gamma)\leq 2\sqrt{2}(\eta+\gamma)\quad\text{and}\quad c\leq \frac{16\gamma\eta}{9}.
\]
$(f_1,f_1)$ is a pure equilibrium if and only if 
\[
5\nu\geq 4\eta\quad\text{and}\quad 
c\geq\max\left\{\frac{8\gamma(\eta+\nu+2\gamma)}{9},\frac{(2\eta+3\gamma-\nu)^2}{4}-\frac{(\eta+\nu)^2}{9}\right\}.
\]
$(f_2,f_2)$ is a pure equilibrium if and only if 
\[
3\nu\leq 2\sqrt{2}\eta\quad\text{and}\quad
c\geq\max\left\{\frac{16\gamma(\eta+\gamma)}{9},\frac{(\nu+2\gamma)^2}{2}-\frac{4\eta^2}{9}\right\}.
\]
\end{Proposition}

\begin{proof} 
A diagonal entry of the payoff matrix corresponds to a symmetric equilibrium precisely when it's a column maximum. Since the 
arguments are the same as before, we leave the details to the reader.

The inequalities $P_{11}\geq P_{21},P_{31},P_{41}$ are equivalent to 
\[
5\nu\geq 4\eta-\gamma,\quad c\leq\frac{8\gamma(\eta+\nu)}{9},\quad 
c\leq \frac{(\eta+2\gamma+\nu)^2}{9}-\frac{(2\eta-2\gamma-\nu)^2}{4},
\]
respectively.

The inequalities $P_{22}\geq P_{12}$ is equivalent to $3(\nu+\gamma)\leq2\sqrt{2}(\eta+\gamma)$; $P_{22}\geq P_{32}$ is 
equivalent to $2\sqrt{2}(\eta+\gamma)\geq3(\nu-\gamma)$, which is subsumed by the previous constraint since $\gamma>0$; 
and $P_{22}\geq P_{42}$ is equivalent to $c\leq\frac{16\gamma\eta}{9}$.

The inequalities $P_{33}\geq P_{13},P_{23},P_{43}$ are equivalent to 
\[
c\geq\frac{8\gamma(\eta+\nu+2\gamma)}{9}, c\geq \frac{(2\eta+3\gamma-\nu)^2}{4}-\frac{(\eta+\nu)^2}{9},\quad 
5\nu\geq 4\eta,
\]
respectively.

The inequalities $P_{44}\geq P_{14},P_{24},P_{34}$ are equivalent to 
\[
c\geq\frac{(\nu+2\gamma)^2}{2}-\frac{4\eta^2}{9},\quad c\geq\frac{16\gamma(\eta+\gamma)}{9},\quad3\nu\leq 2\sqrt{2}\eta,
\]
respectively.
\end{proof}

We summarize the preceding as

\begin{Theorem} \label{thm:pure-equilibria} 
Under the assumptions of \eqref{eq:param-constraints}, the only possible pure Nash equilibria occur at 
$(d_1,f_1)$ \& $(f_1,d_1)$, $(d_2,f_2)$ \& $(f_2,d_2)$, $(d_{1},d_{1})$, $(d_{2},d_{2})$, $(f_{1},f_{1})$, and $(f_{2},f_{2})$.
Their existence conditions are given by \Cref{prop:pure-asym,prop:pure-sym}.
\end{Theorem}

\begin{figure}[H] \centering
\begin{minipage}[b]{0.48\textwidth}
    \centering
    \includegraphics[width=\textwidth,trim={0 55 0 110},clip]{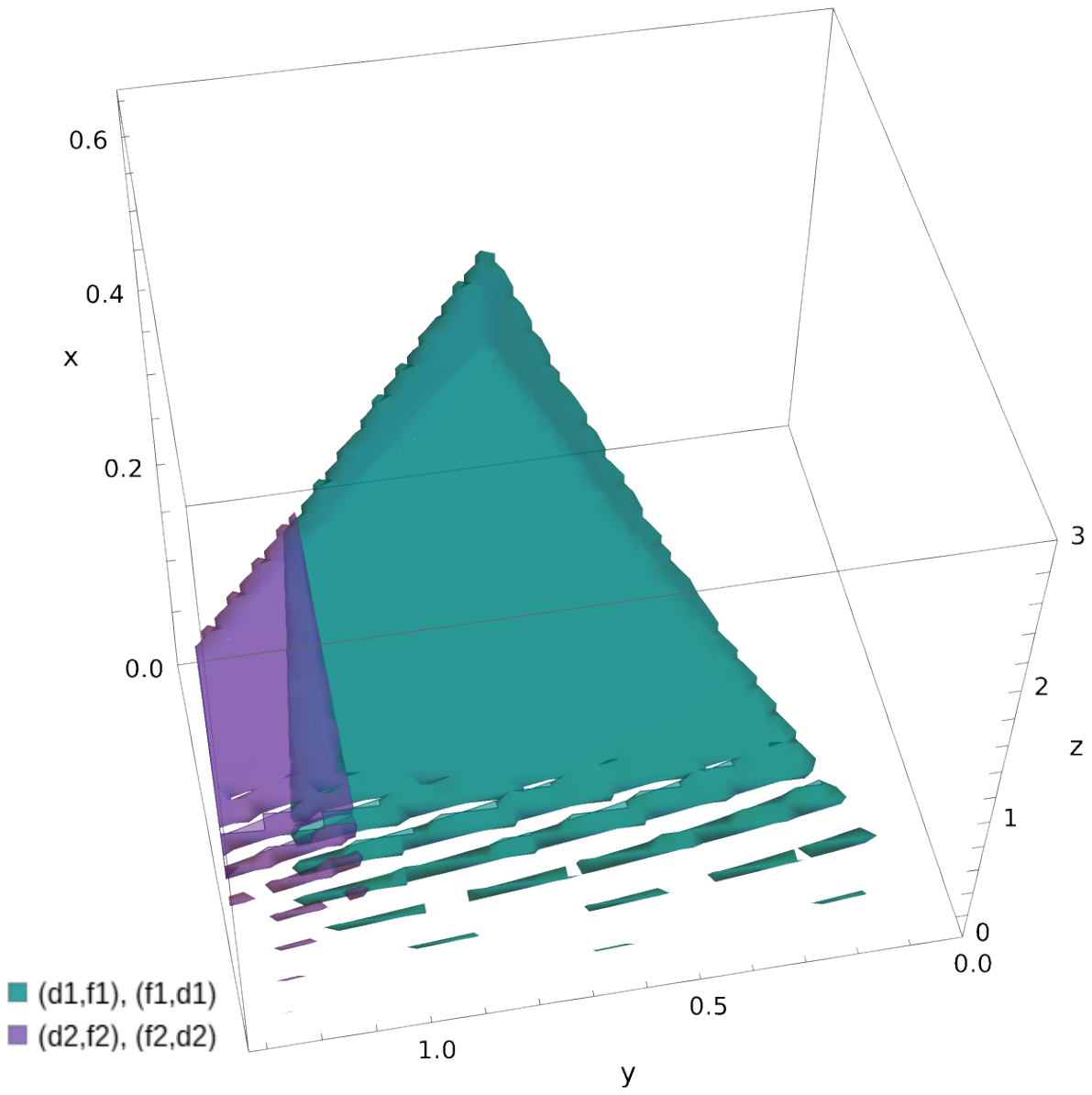}
    \par\smallskip
    (a) Asymmetric pure equilibria
\end{minipage}
\hfill
\begin{minipage}[b]{0.48\textwidth}
    \centering
    \includegraphics[width=\textwidth,trim={0 55 0 110},clip]{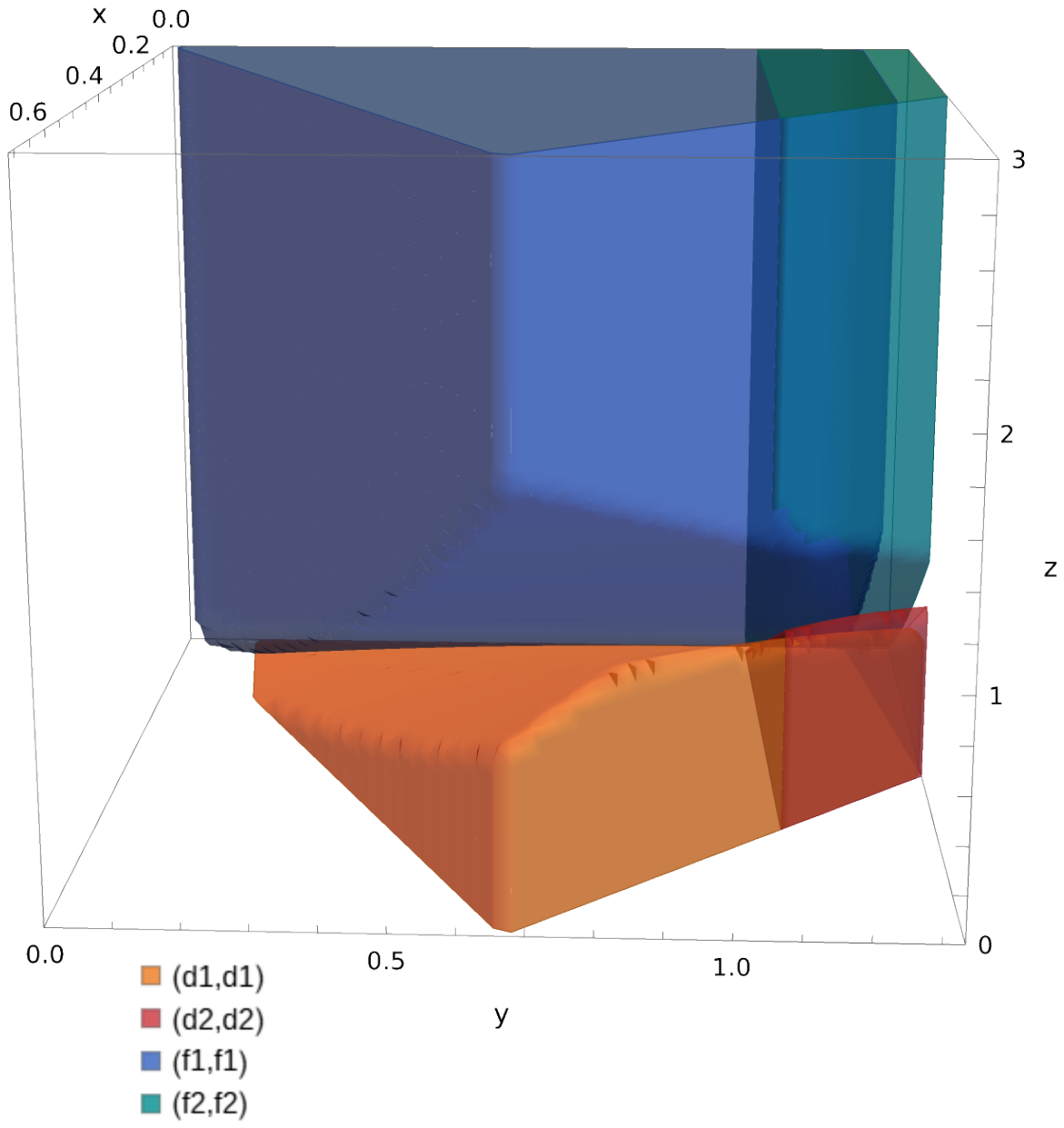}
    \par\smallskip
    (b) Symmetric pure equilibria
\end{minipage}

\caption{
Parameter regions supporting pure-strategy Nash equilibria
in normalized coordinates
$x=\gamma/\nu$, $y=\eta/\nu$, and $z=c/\nu^2$.
Overlapping regions indicate parameter values at which
multiple pure-strategy equilibria coexist.
Both panels are restricted to the admissible parameter region
$0<x<2/3$, $x<y<2(1-x)$, and $z\geq0$,
within the displayed plotting window.
}
\label{fig:pure-equilibria}
\end{figure}

We are also interested in understanding when a fully-mixed symmetric
Nash equilibrium exists. Denote the firms' common probabilities of selecting
from strategies $d_{1},d_{2},f_{1},f_{2}$ by $\boldsymbol{\beta}=(\beta_{1},\beta_{2},\beta_{3},\beta_{4})$.
To check for an equilibrium, we must equate the expected payoffs for
firm $1$ under each strategy. After multiplying by $36$ and collecting
the $c$ terms, we obtain 
\begin{gather*}
4(\eta+2\gamma+\nu)^{2}\beta_{1}+18(\nu+\gamma)^{2}\beta_{2}+4(\eta+4\gamma+\nu)^{2}\beta_{3}+18(\nu+2\gamma)^{2}\beta_{4}-36c\\
=9(2\eta+\gamma-\nu)^{2}\beta_{1}+16(\eta+\gamma)^{2}\beta_{2}+9(2\eta+3\gamma-\nu)^{2}\beta_{3}+16(\eta+2\gamma)^{2}\beta_{4}-36c\\
=4(\eta-2\gamma+\nu)^{2}\beta_{1}+18(\nu-\gamma)^{2}\beta_{2}+4(\eta+\nu)^{2}\beta_{3}+18\nu^{2}\beta_{4}\\
=9(2\eta-2\gamma-\nu)^{2}\beta_{1}+16(\eta-\gamma)^{2}\beta_{2}+9(2\eta-\nu)^{2}\beta_{3}+16\eta^{2}\beta_{4}.
\end{gather*}

Subtracting the third payoff from the first, the fourth payoff from the second, 
and the second payoff from the first, then simplifying the expressions and recalling that
$\boldsymbol{\beta}$ is a probability vector yields the linear system
\begin{align*}
\beta_{1}+\beta_{2}+\beta_{3}+\beta_{4} &=1\\
8\gamma(\eta+\nu)\beta_{1}+18\gamma\nu\beta_{2}
+8\gamma(\eta+2\gamma+\nu)\beta_{3}
+18\gamma(\gamma+\nu)\beta_{4} &=9c\\
27\gamma(4\eta-\gamma-2\nu)\beta_{1}+64\gamma\eta\beta_{2}
+27\gamma(4\eta+3\gamma-2\nu)\beta_{3}
+64\gamma(\gamma+\eta)\beta_{4} &=36c\\
\begin{aligned}
&(7\gamma+8\eta-\nu)(\gamma-4\eta+5\nu)\beta_{1}
+2(\gamma^{2}-8\eta^{2}+9\nu^{2}-16\gamma\eta+18\gamma\nu)\beta_{2}\\
&\quad\;\; +(17\gamma+8\eta-\nu)(5\nu-\gamma-4\eta)\beta_{3}
+2(4\gamma^{2}-8\eta^{2}+9\nu^{2}-32\gamma\eta+36\gamma\nu)\beta_{4}
\end{aligned}
&=0.
\end{align*}
Write $\Lambda$ for its coefficient matrix and set $\mathbf{b}=9\mathbf{e}_{2}+36\mathbf{e}_{3}$
so that the system can be expressed as $\Lambda\boldsymbol{\beta}=c\mathbf{b}+\mathbf{e}_{1}$.
(Here $\mathbf{e}_{k}\in\mathbb{R}^{4}$ is the vector with a one
in position $k$ and zeros elsewhere.) 

To simplify the ensuing analysis, set $s=\gamma/\nu$ and $t=\eta/\nu$ so that the relevant parameter 
restrictions become $0<s<\frac{2}{3}$ and $s<t<2(1-s)$. Factoring $\nu^2$ out 
of the last three rows of $\Lambda$, we get $\Lambda=\text{diag}(1,\nu^2,\nu^2,\nu^2)M(s,t)$ where 
\[
M(s,t)=
\begin{bmatrix}
1&1&1&1\\
8s(1+t)&18st&8s(1+2s+t)&18s(s+t)\\
27s(4-s-2t)&64s&27s(4+3s-2t)&64s(1+s)\\
A&B&C&D
\end{bmatrix},
\]
with $A=(7s+8-t)(s-4+5t)$, $B=2(s^2-8+9t^2-16s+18st)$, $C=(17s+8-t)(5t-s-4)$, 
and $D=2(4s^2-8+9t^2-32s+36st)$. 

\begin{Lemma}
$\det\big(M(s,t)\big)>0$ throughout the admissible parameter region.
\end{Lemma}

\begin{proof}
To simplify the analysis, subtract the first column from each of the others so that a 
cofactor expansion along the first row gives 
\begin{align*}
\det\big(M(s,t)\big)&=\begin{vmatrix}
2s(5t-4) & 16s^{2} & 2s(5t+9s-4)\\
s(27s+54t-44) & 108s^{2} & s(91s+54t-44)\\
B-A & C-A & D-A
\end{vmatrix}\\
&=s^{2}\begin{vmatrix}
10t-8 & 16s & 10t+18s-8\\
27s+54t-44 & 108s & 91s+54t-44\\
B-A & C-A & D-A
\end{vmatrix}
=s^{4}F(s,t),
\end{align*}
where
\begin{align*}
F(s,t)&=6080-5344t+3880t^{2}+3408s+1208st-9656s^{2}\\
&=3880\left(t-\frac{5344-1208s}{7760}\right)^{2}+\frac{H(s)}{15520}
\end{align*}
with $H(s)=65803264+65803264s-151320384s^{2}$. Since $H$ is strictly concave, its minimum on $[0,2/3]$ occurs at an 
endpoint, and we compute $H(0)=65803264$, $H(2/3)=\frac{127255808}{3}$, both of which are positive.
This shows that $F(s,t)>0$ throughout the region and the result follows.
\end{proof}

Now our original system can be represented as $M(s,t)\boldsymbol{\beta}=\mathbf{e}_{1}+\frac{c}{\nu^2}\mathbf{b}$
and the preceding lemma shows that it has a unique solution throughout the admissible region.
Write $M_{j}(\mathbf{u})$ for the matrix obtained from $M(s,t)$ by replacing the $j^{\text{th}}$ column with 
$\mathbf{u}$. Since the determinant is a multilinear function of the 
columns, we can write $\det\big(M_{j}(\mathbf{e}_{1}+\frac{c}{\nu^2}\mathbf{b})\big)=p_{j}(s,t)+\frac{c}{\nu^2}q_{j}(s,t)$ 
where $p_{j}(s,t)=\det\big(M_{j}(\mathbf{e}_{1})\big)$ and $q_{j}(s,t)=\det\big(M_{j}(\mathbf{b})\big)$ are polynomials in 
$s=\gamma/\nu$ and $t=\eta/\nu$, independent of $c$ that can be explicitly computed as $3\times 3$ determinants 
(using the column subtraction trick). Cramer's rule therefore gives 
\[
\beta_{j}=\frac{p_{j}(s,t)+(c/\nu^2)q_{j}(s,t)}{\det\big(M(s,t)\big)},\quad j=1,2,3,4.
\]

While the constraints are affine in $c$, the polynomials are still pretty unwieldy, so we content 
ourselves with examples showing that there are admissible parameter values where a fully-mixed symmetric 
equilibrium does exist and regions where it does not. (By continuity, there is an open set containing each 
point where existence/nonexistence holds throughout.)

\begin{Example}
Let $\nu=1$, $\gamma=\frac{1}{2}$, and $\eta=\frac{17}{20}$. One can check that these satisfy the constraints 
together with both $c=\frac{1}{2}$ and $c=\frac{21}{20}$. However, the former yields
$\boldsymbol{\beta}\approx(0.3219,1.3772,-0.1018,-0.5973)$ while the latter produces 
$\boldsymbol{\beta}\approx (0.2836,0.2635,0.2232,0.2298)$, which is fairly close to uniform on all strategies.
\end{Example}

We summarize these observations in the following theorem.
\begin{Theorem} 
\label{thm:mixed-equilibria} 
Suppose the model parameters satisfy \eqref{eq:param-constraints}, and let $s=\gamma/\nu$, $t=\eta/\nu$.
\begin{enumerate}
\item There exist nonempty open subsets of $S$ throughout which a fully-mixed symmetric Nash equilibrium exists 
and nonempty open subsets throughout which none does.

\item A necessary and sufficient condition for existence is 
\[
\nu^{2}p_{j}\big(\tfrac{\gamma}{\nu},\tfrac{\eta}{\nu}\big)+cq_{j}\big(\tfrac{\gamma}{\nu},\tfrac{\eta}{\nu}\big)>0
\quad\text{for each }j=1,2,3,4
\]
where $p_j$ and $q_j$ are the polynomials defined above.

\item Whenever such an equilibrium exists, it is unique.
\end{enumerate}
\end{Theorem}

Of course, every finite symmetric game has a symmetric mixed strategy equilibrium, 
so in regions where a fully-mixed symmetric equilibrium does not exist, one with a smaller 
support will.

\section{Strategic Timing and Location: Intuition and Discussion }
\label{sec:discussion}

The World Bank reports that global trade remained weak and uncertainty was elevated due to geopolitical tensions and trade 
fragmentation in the post-pandemic era. Alongside tight financial conditions, these factors posed important constraints to global 
investment and economic activity \citep{WorldBank2024} . It is therefore important to understand how firms make entry decisions regarding 
timing and market choice (domestic or foreign) in today’s environment.

In this section, we discuss the strategic timing of entry into either the domestic or the foreign market. Timing determines the market 
structure (Cournot or Stackelberg). Entering in the same period, such as $(d_1, d_1)$ with low domestic sunk cost, $(f_1, f_1)$ with high 
domestic sunk cost, or with a relative foreign marginal-cost advantage results in a Cournot market structure at home or abroad, respectively. 
However, if the adverse demand shock is sufficiently large, the incentive to enter in period $1$ is less attractive, and the game reduces to 
either symmetric ($(d_2, d_2)$, $(f_2, f_2)$) or asymmetric ($(d_2, f_2)$, $(f_2, d_2)$) Cournot in period $2$. Following 
\Cref{thm:pure-equilibria}, it is clear that $(d_1,d_1)$ is the result when domestic sunk cost is low, $(d_1,f_1)$ or $(f_1,d_1)$ results from 
intermediate sunk cost, and $(f_1,f_1)$ results when sunk cost is high. These threshold patterns are close to those of \citet{Helpman1984} 
and \citet{AntrasYeaple2014}.

\Cref{thm:mixed-equilibria} , which examines the fully mixed symmetric Nash equilibria across all four time-location strategies 
$(d_1, d_2, f_1, f_2)$, shows that such equilibria exist. Location choice shifts competitive leverage. Whenever such an equilibrium exists (i.e., when 
firms randomize with positive probabilities), the equilibrium probability distribution is unique. This leads firms to randomize over entry and 
location to keep rivals indifferent, resulting in a Stackelberg leader and a follower. There are parameter regions in which a fully mixed equilibrium 
exists and others in which it does not. The condition for a mixed-strategy equilibrium is stated. 

The mixed-strategy timing equilibrium arises from the competing incentives of early versus delayed entry. A firm that enters in the first 
period gains leadership status, benefits from first-mover advantages, and influences the market outcome, while the other firm is relegated 
to follower status. Delaying entry until period two allows firms to observe the dissipation of demand disturbances and make more informed 
decisions about production and market location. By committing to early entry, the firm influences the Stackelberg structure, shapes rivals' 
decisions, and secures leadership status. This mechanism is closely related to the leadership status in \citet{FudenbergTirole1984} and 
\citet{Etro2008}. Neither strategy dominates in all states of nature. Consequently, firms randomize over entry timing according to the derived 
equilibrium probability. The equilibrium timing strategy reflects a trade-off between the value of commitment and leadership status and 
the value of demand information. 

The numerical example shows three key findings. First, foreign-market entry follows a threshold rule. Firms enter foreign markets only 
when demand conditions are sufficiently favorable relative to the domestic sunk investment costs. Second, leadership creates measurable 
advantages under demand disturbances. Although both firms benefit from favorable demand realizations (demand premium), leaders 
capture larger gains due to their strategic position. Third, demand disturbances (shocks or premiums) generate mixed strategies for both 
timing and market-location decisions. Even though firms are identical and risk-neutral, strategic interaction, demand disturbances, and 
strategic uncertainty incentivize randomized entry behavior. These results show how demand shocks (premiums), strategic uncertainty 
(probabilities of timing and location entry), production costs, sunk costs, and strategic commitment jointly determine international 
market-entry decisions.

Recent research underscores the importance of information in shaping firm behavior. \citet{OhOetzel2022} emphasize the importance of 
resilience and adaptation for multinational firms facing disruptions and uncertainty. Their analysis suggests that firms increasingly rely on 
information processing and flexibility in making strategic decisions, opening the door to extending our paper on information acquisition. 
The rapid development of digital platforms in recent years has created new opportunities for firms. As \citet{QiEtAl2020} note, cross-border 
e-commerce offers firms a way to access foreign markets at lower entry costs and with reduced risk, but firms’ choice to engage in 
cross-border e-commerce depends on internal firm characteristics and external market conditions. We plan to incorporate the option of 
e-commerce into our model in future research. 

\section{Conclusion and Discussion}
\label{sec:conclusion}

This paper builds on dynamic competition to develop a unified framework that links firms’ timing and location decisions. We construct a 
two-period model in which firms simultaneously decide whether to enter early or wait, whether to produce domestically or abroad, and 
how much to produce once period-one demand uncertainty, an adverse shock or a positive premium, is resolved. We solve a closed-form 
quantity game under both Cournot competition and a Stackelberg hierarchy, offering a richer perspective on strategic market entry. The 
study derives the structure of pure equilibria in terms of domestic sunk cost, marginal cost, and demand disturbances; derives fully 
mixed symmetric Nash equilibria in which firms randomize entry time and location; and identifies the viable parameter space. 

The study consists of three main results. First, we identify a profitability threshold, along with the costs and demand disturbances that 
shape entry timing and location, and examine how these thresholds affect market structure. Second, entry timing influences first-mover 
advantages and can create a Stackelberg-type hierarchy in which a leader emerges and others follow. Third, when firms randomize both 
entry timing and location under demand disturbances, a leadership-follower Stackelberg equilibrium can emerge; when it exists, it is 
unique. In doing so, this paper extends \citet{HamiltonSlutsky1990} and \citet{HorstmannMarkusen1992}. The analysis could be extended 
to a large number of firms, changes in the information set, and nonlinearities in demand and cost.


\section*{Acknowledgments}

The mixed-equilibrium analysis was carried out using
Wolfram Language with input from the Wolfram AI Assistant
and ChatGPT (GPT-6). The figures were created using
Mathematica with significant assistance from ChatGPT.
The remainder of the analysis and all of the writing is
our own. All computer-assisted computations were
independently verified by the authors and we assume
full responsibility for their accuracy.


\bibliographystyle{plainnat}
\bibliography{entry_timing_choice}


\end{document}